\documentclass[11pt,a4paper]{article}

\usepackage[margin=1in]{geometry}
\usepackage[T1]{fontenc}
\usepackage[utf8]{inputenc}
\usepackage{lmodern}
\usepackage{microtype}

\usepackage[authoryear]{natbib}

\usepackage{siunitx}
\usepackage{graphicx}
\usepackage{epstopdf}   
\usepackage{amsmath}
\usepackage{amssymb}
\usepackage{mathrsfs}
\usepackage{multirow}
\usepackage{xcolor}     
\usepackage{pgfplots}
\usepackage{pgfplotstable}
\usepackage{lineno}

\usepackage[labelfont=bf]{caption}
\usepackage{authblk}

\usepackage[colorlinks=true,linkcolor=blue,citecolor=blue,urlcolor=blue]{hyperref}

\pgfplotsset{compat=1.3}
\pgfplotsset{every axis legend/.append style={
    at={(1.05,1)},
    anchor=north west,font=\small}}

\title{Inverse modeling of thermal expansion coefficients in heterogeneous biological tissue, with application to porcine liver}

\author[1,*]{Prakarsh Pandey}
\author[1,3,*]{Alexander McGhee}
\author[2]{Audrey Evans}
\author[2]{Susan Hagness}
\author[2]{Chu Ma}
\author[1]{Christian Franck}
\author[1]{Shiva Rudraraju\textsuperscript{\textdagger}}
\affil[1]{Department of Mechanical Engineering, University of Wisconsin-Madison, Madison, WI, USA}
\affil[2]{Department of Electrical and Computer Engineering, University of Wisconsin-Madison, Madison, WI, USA}
\affil[3]{Department of Biomedical Engineering, University of Arizona, Tucson, AZ, USA}
\affil[*]{Co-first authors}

\date{}   

\begin{document}
\maketitle
{\renewcommand\thefootnote{\textdagger}\footnotetext{Corresponding author: shiva.rudraraju@wisc.edu}}

\begin{abstract}
The thermal expansion of biological tissues is very relevant to energy-based therapeutic interventions, yet the coefficient of thermal expansion (CTE) remains insufficiently characterized, particularly its spatial variation and directional dependence. In this work, we develop an inverse modeling framework based on linear thermoelasticity and the finite element method to estimate CTE tensor fields from experimentally measured strain fields. For prescribed elastic properties and temperature changes, the formulation incorporates mechanical equilibrium and boundary conditions and estimates CTE coefficients by minimizing a discrete equilibrium residual. We evaluate the framework using one- and two-dimensional numerical examples with uniform and spatially varying CTE, including isotropic and orthotropic cases. The verification studies show close agreement for uniform CTE distributions and recover the spatial patterns of heterogeneous distributions. We then apply the framework to experimental measurements of a porcine liver specimen, where full-field strain data are obtained using digital image correlation (DIC) over temperature intervals spanning approximately $35^\circ C$ to $50^\circ C$. The computed CTE values are on the order of $10^{-4}$~$^\circ C^{-1}$ and reveal anisotropic thermal expansion behavior in the porcine liver tissue. This demonstrates a methodology for characterizing the thermal expansion coefficients of biological tissues, and provides a numerical framework to bridge the gap between full-field experimental measurements and mechanistically grounded thermal characterization.
\end{abstract}


\section{Introduction}
Thermal expansion of biological tissues occurs during heating by many energy-based techniques such as microwave, radiofrequency, and infrared treatments, as well as ultrasound therapies \citep{Kok2020-ay,Habash2018-ge,Evans2023-bf}. Using these therapies requires accurate measurement and control of temperature distribution throughout the duration of treatment, as well as effective treatment planning to optimize tissue temperature and thermal exposure while minimizing damage to normal tissues~\citep{Habash2018-ge}. To effectively plan these treatments, the thermal and mechanical properties of the tissue must be well characterized \citep{Crezee2016-pc}. However, the thermomechanical behavior of the liver and many other tissues remains insufficiently characterized, particularly its spatial variation and directional dependence, motivating full-field measurements of tissue deformation during heating~\citep{Dagro2021-cu}.

Thermal expansion of tissue is characterized by the coefficient of thermal expansion (CTE), traditionally denoted by $\alpha$, which relates temperature change to stress-free thermal strain. For uniform heating and free expansion of a one-dimensional specimen, with $\alpha$ constant over the temperature interval, $\Delta L=\alpha L_0\Delta T$, where $L_0$ is the reference length. The engineering strain is $\varepsilon=\Delta L/L_0$, so $\alpha=\varepsilon/\Delta T$ under these conditions. However, in 2D or 3D, CTE is generally represented by a symmetric second-order tensor with up to three and six independent components, respectively. Material symmetries can reduce this number. Isotropic thermal expansion is represented by $\boldsymbol{\alpha}=\alpha\mathbf{I}$ and requires only one independent coefficient in any dimension. When mechanical constraints or spatial variations in thermal expansion generate stress, measured strain contains both elastic and thermal contributions. Estimating CTE from such data requires mechanical equilibrium, constitutive relations, and boundary conditions to be included in the inverse problem.

Several methods have been employed to examine thermal expansion in biological tissues, including dilatometry and thermomicroscopy \citep{Mendez1960-pn, Dagro2021-cu}. The main objective of these techniques is to quantify tissue deformation during controlled temperature changes. However, the change in length may be small, and biological tissues are often heterogeneous, which complicates accurate measurements. To address this, microscopy can be combined with full-field deformation measurements. Digital image correlation (DIC) \citep{Yang2022-kk} resolves surface displacement and strain, while digital volume correlation (DVC) \citep{Bar-Kochba2015-jm} uses volumetric image data to measure internal deformation. Combining microscopy with DIC has revealed spatially heterogeneous and temperature-dependent thermal deformation in brain tissue \citep{Dagro2021-cu}. DIC provides non-contact, full-field measurements of displacement and strain in biological tissues \citep{Palanca2016-ro}. The method analyzes patterns on the surface of a specimen and tracks their deformation under various conditions. By comparing images taken before and after deformation, DIC can generate detailed maps of displacement and strain across the tissue. This approach has been applied to problems in biomechanics \citep{Maiti2016-dq,Stout2016-qd,Summey2023-pj}, tissue mechanics \citep{Felfelian2019-yp,Rizzuto2016-iq,Zhou2016-db}, and the evaluation of medical implants\citep{Yoon2021-pj,Demachkia2022-uz}. For CTE estimation, these measurements must be interpreted using the mechanical assumptions of the specimen and the experiment. Inverse approaches for CTE identification have also been developed for engineering materials. Kanai et al. used the virtual fields method to identify the CTEs of bonded dissimilar materials from DIC displacement measurements \citep{Kanai2019CTE}.

In this work, we develop a finite element inverse model for estimating CTE tensor fields from measured strains, with elastic properties and temperature changes treated as prescribed inputs. First, we derive an inverse system from weak equilibrium and estimate the CTE by minimizing the discrete equilibrium residual using least squares. This formulation treats CTE as a second-order symmetric tensor field that can vary spatially, enabling the characterization of both anisotropic and heterogeneous thermal expansion behavior. Second, we systematically verify the inverse framework through various test cases with increasing complexity of CTE distribution, progressing from one-dimensional problems to two-dimensional problems with both uniform and spatially varying CTE distributions. These verification studies assess recovery accuracy and identify discrepancies in the reconstructed CTE fields, particularly near domain boundaries. Third, we demonstrate the practical utility of the framework by applying it to experimental measurements of a porcine liver specimen, where full-field strain data obtained via DIC are used to compute CTE tensors over several temperature intervals. Thus, the framework seeks to bridge the gap between full-field experimental measurements and mechanistically grounded thermal characterization.

The remainder of this paper is organized as follows. Section~2 presents the mathematical formulation of the inverse problem, including the governing equations for thermoelasticity, the weak formulation for both the forward and inverse problems, and the finite element discretization. Section~3 presents the numerical verification examples. Section~4 describes the application of the framework to experimental measurements of porcine liver tissue, including the experimental setup, DIC-based strain measurements, and the computed CTE values. Finally, Section~5 provides concluding remarks and discusses directions for future work.  

\section{Mathematical formulation of the inverse problem} 
Inverse modeling in the context of partial differential equations (PDEs) seeks to determine unknown model parameters or inputs, including material properties, initial conditions and/or boundary conditions, from observed data. Here, we present an inverse modeling numerical framework based on the finite element method (FEM) to estimate the CTE of an elastic material from measured deformation fields. The material is modeled as a linear thermoelastic solid undergoing infinitesimal deformation, with its elastic properties treated as prescribed input. We first introduce the forward boundary value problem (BVP) that solves for the displacement field due to thermal expansion in an elastic body. The formulations presented use both the direct and indicial notation, and when using direct notation we indicate vectorial and tensorial quantities with bold symbols.
\par
Given a domain, $\Omega$, bounded by its surface $\partial \Omega$, the evolution of the displacement field ${\bf u ({\bf X})}$, \textcolor{black}{in the reference configuration {\bf X}}, is tracked by the infinitesimal-strain tensor $\boldsymbol{\varepsilon}({\bf u})$, where: 
\begin{equation}
    \boldsymbol{\varepsilon} ({\bf u})=\frac{1}{2}(\nabla{\bf u} + (\nabla {\bf u})^T)
    \label{eqn:kinematics}
\end{equation}
\noindent The stress-strain relation (Hooke's law) for linear elasticity under thermal expansion is:  
\begin{equation}
    \boldsymbol{\sigma} ({\bf u})=\mathbb{C}:(\boldsymbol{\varepsilon ({\bf u}})-\Delta T
    \,\boldsymbol{\alpha})
    \label{eqn:constitutive}
\end{equation}

\noindent Here, $\Delta T=T-T_0$ is the temperature change from a reference temperature $T_0$ , $\mathbb{C}({\bf X})$ is the fourth-order elasticity tensor and $\boldsymbol{\alpha}({\bf X})$ is the second-order CTE tensor.  Both material tensors may vary spatially to represent tissue heterogeneity. The CTE tensor is symmetric because it relates a scalar temperature change to a symmetric thermal-strain tensor. It permits anisotropic thermal expansion; isotropic expansion is recovered when \(\boldsymbol{\alpha}=\alpha\mathbf{I}\), where \(\mathbf{I}\) is the identity tensor. Under quasi-static mechanical equilibrium and in the absence of body forces, the strong form of the forward thermoelastic problem is stated as follows: 

Given the elasticity tensor $\mathbb{C}(\mathbf{X})$, the CTE tensor $\boldsymbol{\alpha}(\mathbf{X})$, the temperature change $\Delta T$, and the prescribed boundary data,
find the displacement field $\mathbf{u}:\Omega\rightarrow\mathbb{R}^{d}$, such that,
\begin{equation}
    \begin{aligned}
        \nabla\cdot\boldsymbol{\sigma}(\mathbf{u})
        &= \mathbf{0}
        && \text{in } \Omega, \\
        \mathbf{u}
        &= \mathbf{g}
        && \text{on } \partial\Omega_g, \\
        \boldsymbol{\sigma}(\mathbf{u})\cdot\mathbf{n}
        &= \mathbf{h}
        && \text{on } \partial\Omega_h. 
    \end{aligned}
    \label{eqn:equilibrium}
\end{equation}

Here, $d$ is the spatial dimension and $\mathbf{n}$ is the outward unit normal to boundary surface $\partial\Omega$. The Dirichlet and Neumann boundary portions, $\partial\Omega_g$ and $\partial\Omega_h$, are disjoint and their closure covers $\partial\Omega$. The fields $\mathbf{g}$ and $\mathbf{h}$ prescribe the displacement and traction, respectively. Sufficient displacement constraints are assumed to eliminate rigid-body motions.\\
For prescribed boundary conditions, material properties and temperature change the forward problem determines the deformation \(\mathbf{u}\). The inverse problem instead uses the measured deformation field to estimate \(\boldsymbol{\alpha}\), subject to the same governing equations and boundary conditions.

\subsection{Weak formulation of the forward problem}
For solving the forward problem to compute the displacement field using FEM, we pose the governing equation as a weak (integral) formulation. The weak form follows by multiplying the equilibrium equation by a test function that vanishes on the Dirichlet boundary and integrating by parts. We define the admissible displacement and test spaces as:
\[
\begin{aligned}
\mathcal{S}_u
&=
\left\{
\mathbf{v}\in[H^1(\Omega)]^d
\;\middle|\;
\mathbf{v}=\mathbf{g}
\text{ on }\partial\Omega_g
\right\},\\
\mathcal{V}_u
&=
\left\{
\mathbf{w}\in[H^1(\Omega)]^d
\;\middle|\;
\mathbf{w}=\mathbf{0}
\text{ on }\partial\Omega_g
\right\}.
\end{aligned}
\]
Here, $[H^1(\Omega)]^d$ is the space of vector-valued functions whose components and first weak derivatives are square-integrable.

The weak problem is to find $\mathbf{u}\in\mathcal{S}_u$ such that
\begin{equation}
    \int_{\Omega} w_{i,j}\,\sigma_{ij}(\mathbf{u})\,dV
    =
    \int_{\partial\Omega_h} w_i h_i\,dS
    \qquad
    \forall\,\mathbf{w}\in\mathcal{V}_u.
    \label{eqn:weak_forward}
\end{equation}
Repeated indices imply summation, and $w_{i,j}=\partial w_i/\partial X_j$.
In the subsequent inverse formulation, we assume $\mathbf{h}=\mathbf{0}$ on $\partial\Omega_h$, so the boundary
integral vanishes. We next use this equilibrium relation to formulate the weak form of the inverse problem to determine the CTE from measured deformation fields.

\subsection{Weak formulation of the inverse problem}

The inverse problem seeks to determine the CTE tensor $\boldsymbol{\alpha}(\mathbf{X})$ from the measured strain field $\boldsymbol{\varepsilon}^{\mathrm{exp}}(\mathbf{X})$, with the elasticity tensor, temperature change, and boundary conditions prescribed. When displacement measurements are available, the strain field is obtained from the infinitesimal strain--displacement relation given by Equation~\eqref{eqn:kinematics}.

For each trial CTE field $\boldsymbol{\alpha}$, let
$\mathbf{u}_{\boldsymbol{\alpha}}\in\mathcal{S}_u$ denote the solution of the forward weak problem defined in Section~2.1.
A general formulation of the inverse problem minimizes the difference between the measured and predicted strains:
\begin{equation}
    \mathcal{J}(\boldsymbol{\alpha})
    =
    \int_{\Omega}
    \left\|
        \boldsymbol{\varepsilon}^{\mathrm{exp}}
        -
        \boldsymbol{\varepsilon}
        (\mathbf{u}_{\boldsymbol{\alpha}})
    \right\|_F^2\,dV,
    \label{eqn:strain_objective}
\end{equation}
where $\|\cdot\|_F$ denotes the Frobenius norm. The inverse problem estimates  $\boldsymbol{\alpha}^{*}$, such that:
\begin{equation}
    \boldsymbol{\alpha}^{*}
    \in
    \operatorname*{arg\,min}_{\boldsymbol{\alpha}\in\mathcal{A}}
    \mathcal{J}(\boldsymbol{\alpha}),
    \label{eqn:general_inverse}
\end{equation}
where $\mathcal{A}$ is the chosen class of admissible symmetric CTE fields. The predicted displacement is constrained to satisfy the forward weak problem for each trial field.

To construct a direct inverse system, we first consider the condition of exact agreement between the measured and predicted strains. Substituting
$\boldsymbol{\varepsilon}(\mathbf{u}_{\boldsymbol{\alpha}})
=\boldsymbol{\varepsilon}^{\mathrm{exp}}$ into the forward weak form, with $\mathbf{h}=\mathbf{0}$ on $\partial\Omega_h$, gives
\begin{equation}
    \int_{\Omega}
    w_{i,j}C_{ijkl}\,\Delta T\,\alpha_{kl}\,dV
    =
    \int_{\Omega}
    w_{i,j}C_{ijkl}\,
    \varepsilon^{\mathrm{exp}}_{kl}\,dV
    \qquad
    \forall\,\mathbf{w}\in\mathcal{V}_u.
    \label{eqn:inverse_weak}
\end{equation}
For prescribed elastic properties and temperature change, this relation is linear in the unknown CTE tensor. Its finite
element discretization gives
\begin{equation}
    \mathbf{K}\boldsymbol{\alpha}=\mathbf{R},
    \label{eqn:inverse_matrix}
\end{equation}
where, in the discrete equations, $\boldsymbol{\alpha}$ denotes the vector of independent CTE coefficients. The matrix $\mathbf{K}$ represents their contribution to weak equilibrium, and $\mathbf{R}$ is assembled from the measured strain field.
The element-level expressions are given in the next subsection.

Measured data may not satisfy Equation~\eqref{eqn:inverse_matrix} exactly because of measurement noise, model discrepancies, and approximation errors. In the present work, we estimate the CTE coefficients \textcolor{black}{($\boldsymbol\alpha^c$)} by minimizing the discrete equilibrium residual:
\begin{equation}
    \begin{aligned}
        \boldsymbol{\alpha}^{c}
        &\in
        \operatorname*{arg\,min}_{\boldsymbol{\alpha}}
        \mathcal{J}_{\mathrm{eq}}(\boldsymbol{\alpha}),\\
        \mathcal{J}_{\mathrm{eq}}(\boldsymbol{\alpha})
        &=
        \left\|
            \mathbf{K}\boldsymbol{\alpha}-\mathbf{R}
        \right\|_2^2,
    \end{aligned}
    \label{eqn:equilibrium_estimate}
\end{equation}
where $\|\cdot\|_2$ is the Euclidean norm.

The equilibrium-residual objective $\mathcal{J}_{\mathrm{eq}}$ generally differs from the strain-mismatch objective $\mathcal{J}$. Both vanish when an
admissible forward solution reproduces the measured strain exactly, but their minimizers need not coincide when an exact fit is unavailable. No explicit additional regularization (e.g. Tikhonov regularization) term is included in the present formulation.

\subsubsection{Matrix form of the inverse problem}
We partition the domain $\Omega$ into finite elements $\Omega_e$ with disjoint interiors. The formulation above applies in any spatial dimension; here, we give the element expressions for the two-dimensional problems considered in this work.

The CTE tensor is approximated as constant within each element:
\begin{equation}
    \left.\boldsymbol{\alpha}_h\right|_{\Omega_e}
    =
    \alpha_{xx}^{e}\mathbf{E}_1
    +
    \alpha_{yy}^{e}\mathbf{E}_2
    +
    \alpha_{xy}^{e}\mathbf{E}_3,
    \label{eqn:cte_approximation}
\end{equation}
where
\[
    \mathbf{E}_1=
    \begin{bmatrix}
        1 & 0\\
        0 & 0
    \end{bmatrix},
    \qquad
    \mathbf{E}_2=
    \begin{bmatrix}
        0 & 0\\
        0 & 1
    \end{bmatrix},
    \qquad
    \mathbf{E}_3=
    \begin{bmatrix}
        0 & 1\\
        1 & 0
    \end{bmatrix}.
\]
The coefficient $\alpha_{xy}^{e}$ contributes to both off-diagonal entries, consistent with the symmetry of the CTE tensor.

For an element with $n_e$ scalar displacement shape functions $N_a^e$, the vector-valued test functions are $N_a^e\mathbf{e}_i$, where $a=1,\ldots,n_e$, $i=1,2$, and $\mathbf{e}_i$ is a Cartesian basis vector. The element contributions can be written as
\[
    \mathbf{K}^{e}
    =
    \begin{bmatrix}
        \mathbf{K}_1^{e} &
        \mathbf{K}_2^{e} &
        \mathbf{K}_3^{e}
    \end{bmatrix},
    \qquad
    \boldsymbol{\alpha}^{e}
    =
    \begin{bmatrix}
        \alpha_{xx}^{e}\\
        \alpha_{yy}^{e}\\
        \alpha_{xy}^{e}
    \end{bmatrix},
    \qquad
    \mathbf{R}^{e}.
\]
For the row associated with the test function
$N_a^e\mathbf{e}_i$, the entries are
\begin{equation}
    \begin{aligned}
        \left(\mathbf{K}_m^{e}\right)_{ai}
        &=
        \int_{\Omega_e}
        N_{a,j}^{e}\,
        C_{ijkl}\,
        \left(\mathbf{E}_m\right)_{kl}\,
        \Delta T\,dV,
        \qquad m=1,2,3,\\
        \left(\mathbf{R}^{e}\right)_{ai}
        &=
        \int_{\Omega_e}
        N_{a,j}^{e}\,
        C_{ijkl}\,
        \varepsilon^{\mathrm{exp}}_{kl}\,dV.
    \end{aligned}
    \label{eqn:inverse_element_integrals}
\end{equation}
Here, $N_{a,j}^{e}=\partial N_a^e/\partial X_j$. Thus, $\mathbf{K}^{e}$ has $2n_e$ rows and three columns, and $\mathbf{R}^{e}$ has $2n_e$ entries. The tensor basis also gives
\[
    \frac{\partial\boldsymbol{\alpha}_h}
         {\partial\alpha_{xx}^{e}}
    =\mathbf{E}_1,
    \qquad
    \frac{\partial\boldsymbol{\alpha}_h}
         {\partial\alpha_{yy}^{e}}
    =\mathbf{E}_2,
    \qquad
    \frac{\partial\boldsymbol{\alpha}_h}
         {\partial\alpha_{xy}^{e}}
    =\mathbf{E}_3
    \qquad \text{in }\Omega_e.
\]

The element contributions are assembled into the global matrix $\mathbf{K}$ and vector $\mathbf{R}$. 

For a heterogeneous CTE field, the coefficients can be independent between elements. A diagonal CTE assumption sets $\alpha_{xy}^{e}=0$, while an isotropic assumption additionally imposes $\alpha_{xx}^{e}=\alpha_{yy}^{e}$. These restrictions determine the number of independent unknowns in the assembled system.

The global coefficients are obtained by solving the least-squares problem in Equation~\eqref{eqn:equilibrium_estimate}. The system may be overdetermined or underdetermined, depending on the CTE parameterization and the displacement test space. Uniqueness of the unregularized least-squares estimate requires
$\mathbf{K}$ to have full column rank; otherwise, multiple minimizers exist. Further, inverse problem Jacobians can be ill-conditioned, thus making the recovered coefficients sensitive to perturbations in the measured data.  Some of these dependencies are demonstrated and studied in the results section.


\section{Inverse model verification and numerical results}

 In this section, we present various example problems for the verification of the proposed inverse framework. We follow a consistent approach for the verification: for each example, we first assume a known CTE distribution, $\boldsymbol{\alpha}({\bf X})$, and solve the forward problem for the displacement field, $\boldsymbol{u}({\bf X})$, for a prescribed temperature change. We then apply the proposed inverse framework to the displacement field computed from the forward problem to recover the CTE distribution $\boldsymbol{\alpha}^c({\bf X})$. The accuracy of the inverse framework is assessed by comparing $\boldsymbol{\alpha}^c({\bf X})$ with the originally assumed $\boldsymbol{\alpha}({\bf X})$.

 We present the examples in order of increasing complexity. We begin with a 1-D problem to establish baseline accuracy (Section~\ref{sec:1D}), then proceed to 2-D problems with uniform CTE distributions for both isotropic and orthotropic materials (Section~\ref{sec:2D_uniform}), and finally examine cases with spatially varying CTE distributions that provide controlled examples of spatial heterogeneity (Section~\ref{sec:2D_heterogeneous}).

 \subsection{One-dimensional verification}
\label{sec:1D}
In a 1-D problem, the CTE is a scalar, which simplifies the inverse problem. The 1-D example serves as a baseline verification and provides insights into the fundamental behavior of the inverse framework before introducing the additional complexities inherent to higher-dimensional problems.

\subsubsection{Problem setup}
Consider a one-dimensional domain $\Omega\mathrel{=}[0,1]$ \textcolor{black}{with one end fixed at $X=0$}, \textcolor{black}{discretized into 128 elements}, where $x_e$ denotes the center coordinate of element $\Omega_e$. We prescribe a spatially varying CTE distribution:
\begin{equation*}
\alpha^e = 2 + \sin(8\pi x_e)
\end{equation*}
which varies sinusoidally between 1 and 3 across the domain. For the forward problem, we assume a spatially varying Young's modulus:
\begin{equation*}
E_f^e = 10 + 4\sin(4\pi x_e)
\end{equation*}
and apply a temperature change of $\Delta T = 4^\circ C$ to compute the resulting displacement field ${\bf u}({\bf X})$.

\subsubsection{Verification with an elastic-modulus mismatch}
In practical applications, elastic properties of the material may not always be known. Therefore, to examine the effect of an elastic-modulus mismatch, we introduce a mismatch between the elastic modulus used in the forward problem ($E_f({\bf X})$ is spatially varying), and the inverse problem ($E_i({\bf X})$ is spatially uniform). This mismatch represents a common scenario - where an analysis may make simplifying assumptions about material properties.

\begin{figure}[!htbp]
\centering
\includegraphics[scale=0.65]{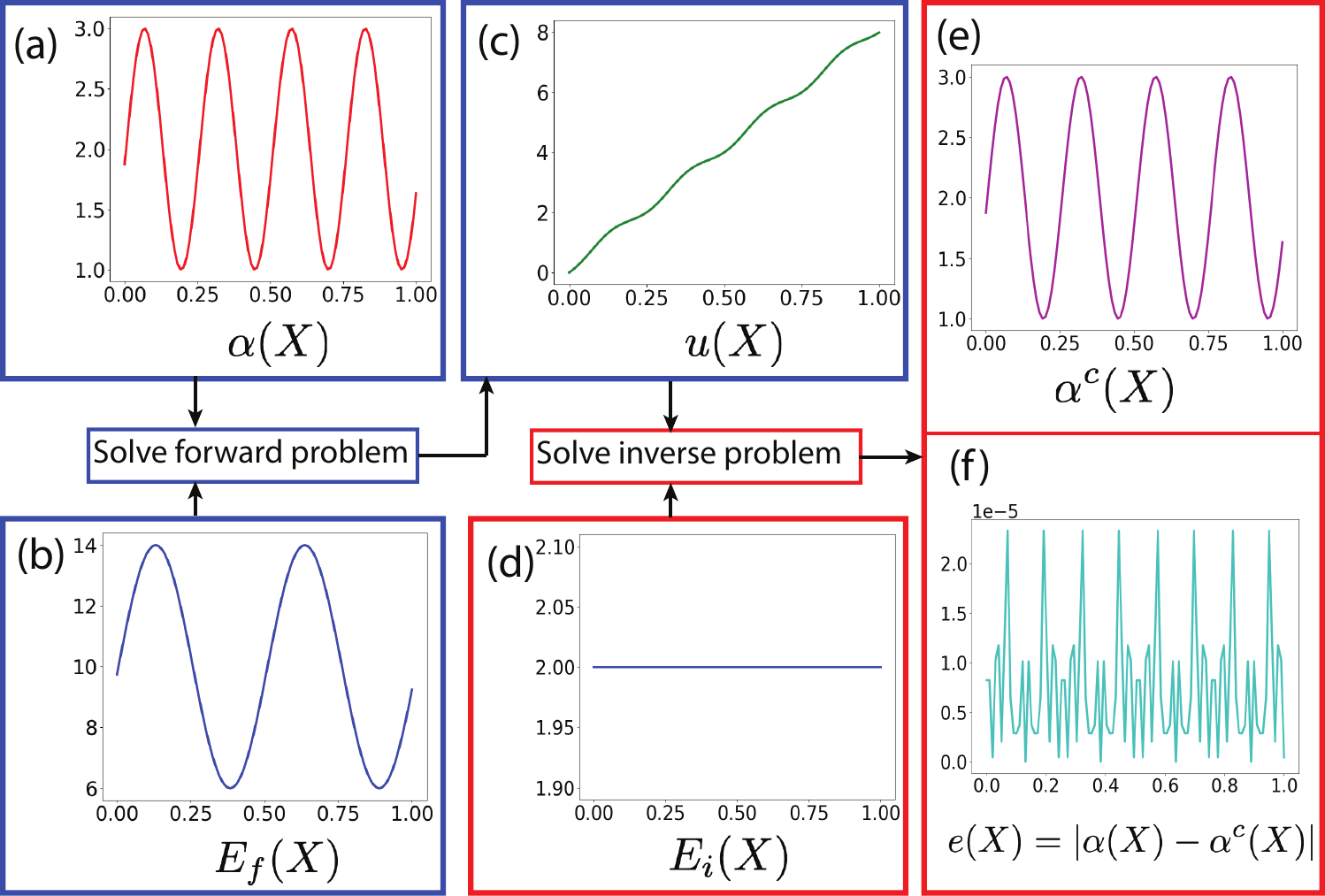}
\caption{Verification of the inverse framework through a 1D example problem. (a), (b) The assumed spatially varying CTE $\alpha({\bf X})$ and elastic modulus $E_f({\bf X})$ used to compute the displacement field $u({\bf X})$ in (c) in the forward problem. (d), (e) The uniform inverse modulus $E_i({\bf X})$ and the CTE $\alpha^c({\bf X})$ recovered by the inverse framework. (f) The pointwise \textcolor{black}{absolute} error $e({\bf X}) = |\alpha({\bf X}) - \alpha^c({\bf X})|$ between the assumed and computed CTE distributions.}
\label{fig:1Dexample}
\end{figure}

We solve the forward problem, and the displacement field obtained is used to compute the CTE distribution ${\alpha}^c({\bf X})$ by applying the inverse framework. Figure~\ref{fig:1Dexample} shows a flowchart of the steps taken to verify the inverse framework and evaluate its accuracy in the given problem.

\subsubsection{Results and discussion}
The CTE distribution $\alpha^c({\bf X})$ computed using the inverse framework shows good agreement with the assumed CTE distribution from the forward problem (absolute error $\approx\,10^{-5}$). As shown in Figure~\ref{fig:1Dexample}, the computed $\alpha^c({\bf X})$ has the same amplitude and spatial frequency as the original sinusoidal CTE distribution $\alpha({\bf X})$. The pointwise error, $e({\bf X})=|\alpha({\bf X})-\alpha^c({\bf X})|$, remains of the order of $10^{-5}$ throughout the domain - thus demonstrating accurate recovery for this case where the elastic modulus is not precisely known.

These results support the correctness of the one-dimensional implementation for the conditions considered. However, the 1D problem does not include the challenges inherent in higher dimensions, such as the tensorial nature of the CTE, boundary effects, and the larger number of unknown CTE components. Therefore, in the following sections, we present 2D examples to assess the performance of the inverse framework for cases of spatially heterogeneous and tensorial form of CTE - as can be expected in biological tissues.

\subsection{Two-dimensional verification: Uniform CTE distributions}
\label{sec:2D_uniform}
The transition from 1D to 2D introduces several complexities to the inverse framework: the CTE in 2D is a second-order tensor with up to three independent components ($\alpha_{xx}, \alpha_{yy}, \alpha_{xy}$), boundary conditions can create non-trivial stress distributions, and the numbers of equations and unknowns depend on the CTE parameterization and the displacement test space.

In this section, we consider problems where the CTE is spatially uniform throughout the domain. We examine two classes of problems: isotropic materials, where the thermal expansion is identical in all directions, and orthotropic materials, where CTE varies with the direction relative to the material's principal axes. In isotropic materials, the CTE tensor has only one independent component due to uniform thermal expansion in all directions. Conversely, in a 2D orthotropic material, the tensor possesses two independent components when aligned with the material's principal axes, but can feature up to three non-zero components if the axes are rotated. As discussed, the number of unknowns to be determined via the inverse framework varies depending on whether the material is isotropic or orthotropic; this variation provides an excellent benchmark for verifying the framework.

\subsubsection{Isotropic materials}
\label{sec:isotropic}

\paragraph{Problem setup}
Consider a square domain $\Omega\mathrel{=} [0, 1] \times [0, 1]$, \textcolor{black}{discretized into $128\times128$ bilinear elements} with uniform isotropic CTE given by $\alpha_{xx} = \alpha_{yy} = 2.0$ and $\alpha_{xy} = 0$ \textcolor{black}{and assume that the material follows the linear thermoelasticity model with Young's modulus $E = 10$ kPa and Poisson's ratio $\nu = 0.3$.}. The domain is subjected to a temperature increment of $\Delta T = 1^\circ C$ under displacement boundary conditions $u_x = 0|_{x=0}$ and $u_y = 0|_{y=0}$, which constrain rigid body motion while permitting free thermal expansion. We solve the forward problem to obtain the displacement field, from which we compute the strain field to be used as input for the inverse framework.

\paragraph{Verification strategy} A key consideration when applying the inverse framework is whether to assume a homogeneous or heterogeneous distribution of the unknown CTE within the material. To investigate the effect of this assumption, we consider two cases: (a) assuming homogeneous $\boldsymbol{\alpha}^c({\bf X})$ throughout the domain, and (b) assuming heterogeneous $\boldsymbol{\alpha}^c({\bf X})$ that varies element-by-element.

\paragraph{Case (a): Homogeneous CTE assumption} For a homogeneous CTE, $\boldsymbol{\alpha}^e=\boldsymbol{\alpha}^c$ for all elements $\Omega_e\in\Omega$. We consider three tensor representations with increasing numbers of independent components.

\begin{enumerate}
    \item[(i)] \textit{Isotropic assumption:} $\boldsymbol{\alpha}^c = \begin{bmatrix} \alpha^c & 0 \\ 0 & \alpha^c \end{bmatrix}$ — a single unknown scalar
    \item[(ii)] \textit{Diagonal anisotropic assumption:} $\boldsymbol{\alpha}^c = \begin{bmatrix} \alpha^c_{xx} & 0 \\ 0 & \alpha^c_{yy} \end{bmatrix}$ — two independent unknowns
    \item[(iii)] \textit{Full symmetric tensor:} $\boldsymbol{\alpha}^c = \begin{bmatrix} \alpha^c_{xx} & \alpha^c_{xy} \\ \alpha^c_{xy} & \alpha^c_{yy} \end{bmatrix}$ — three independent unknowns
\end{enumerate}

\begin{figure}[!htbp]
\centering
\includegraphics[scale=0.55]{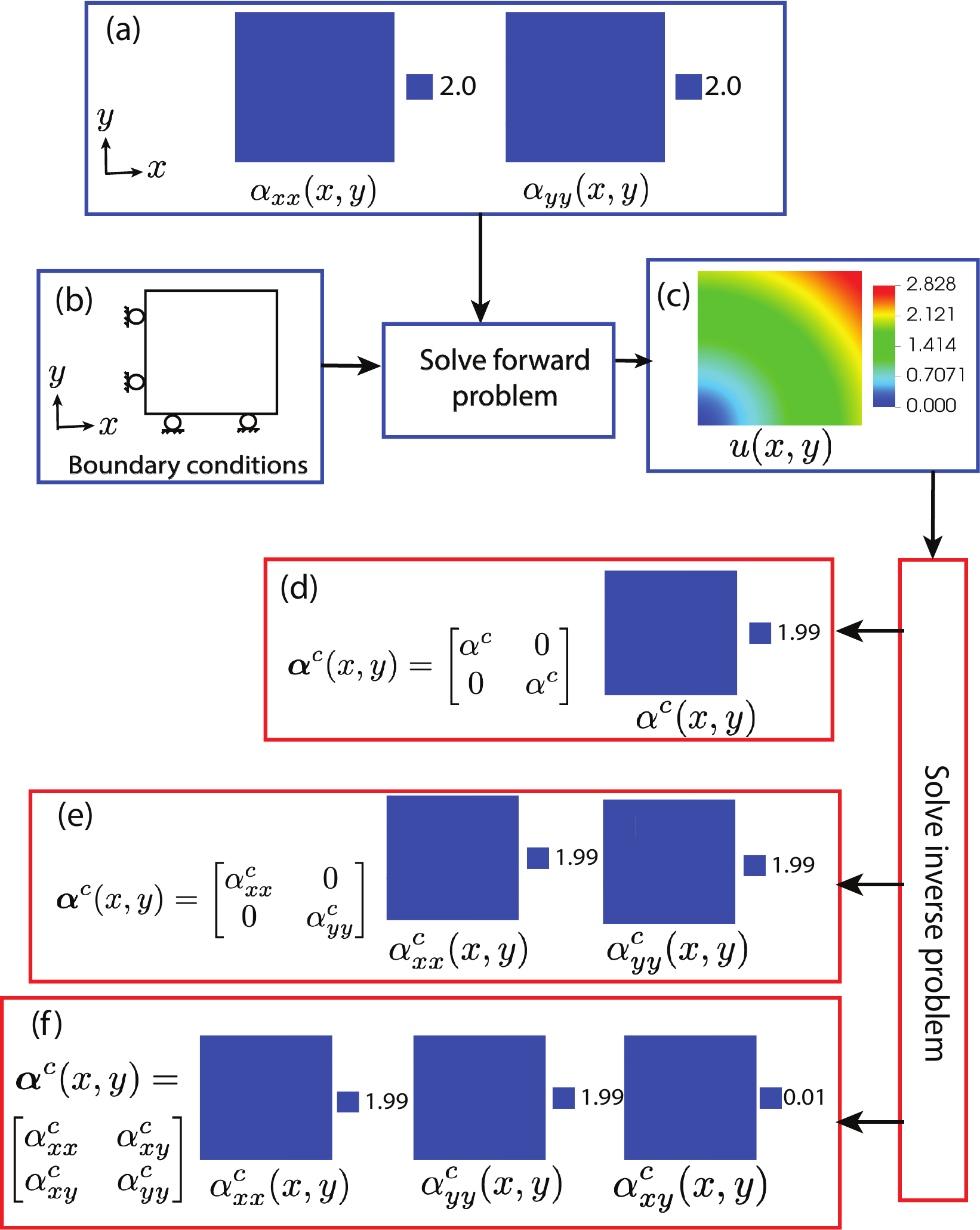}
\caption{Verification of the inverse framework for an isotropic material with uniform CTE under the assumption of homogeneous $\boldsymbol{\alpha}^c$. (a) The assumed CTE distribution: $\alpha_{xx} = \alpha_{yy} = 2.0$, $\alpha_{xy} = 0$. (b) Boundary conditions permitting free thermal expansion. (c) Displacement field computed from the forward problem for $\Delta T = 1^\circ C$. (d)–(f) CTE recovered by the inverse framework under three assumptions of increasing complexity: (d) isotropic, (e) diagonal anisotropic, and (f) full symmetric tensor.}
\label{fig:homogeneousCTE}
\end{figure}

The workflow and results for all three sub-cases are presented in Figure~\ref{fig:homogeneousCTE}. The inverse framework recovers the CTE values with high accuracy across all three sub-cases. Quantitatively, we obtain:

\begin{itemize}
    \item Case (i): $\alpha^c = 1.99$
    \item Case (ii): $\alpha^c_{xx} = 1.99$, $\alpha^c_{yy} = 1.99$
    \item Case (iii): $\alpha^c_{xx} = 1.99$, $\alpha^c_{yy} = 1.99$, $\alpha^c_{xy} = 0.01$
\end{itemize}

These results demonstrate that the inverse framework accurately recovers the true CTE values with approximately 0.5\% relative error for the diagonal components. However, a non-zero value for $\alpha^c_{xy} = 0.01$ is seen in case (iii), despite the true value being zero. This represents an absolute error equal to $0.5\%$ of the prescribed diagonal CTE magnitude - a non-trivial, yet small, error expected from the intrinsic ill-conditioning of inverse formulations applied to limited data.

\paragraph{Case (b): Heterogeneous CTE assumption} We now apply the inverse framework assuming a heterogeneous CTE distribution in the isotropic material, where $\boldsymbol{\alpha}^e$ \textcolor{black}{(CTE within a finite element $\Omega_e$)} varies between elements. This allows us to test whether the inverse framework can correctly identify a uniform distribution when no homogeneity is assumed. The formulation follows Eqs.~\eqref{eqn:cte_approximation} and~\eqref{eqn:inverse_element_integrals}, which were derived for the general heterogeneous case.

\begin{figure}[!htbp]
\centering
\includegraphics[scale=0.55]{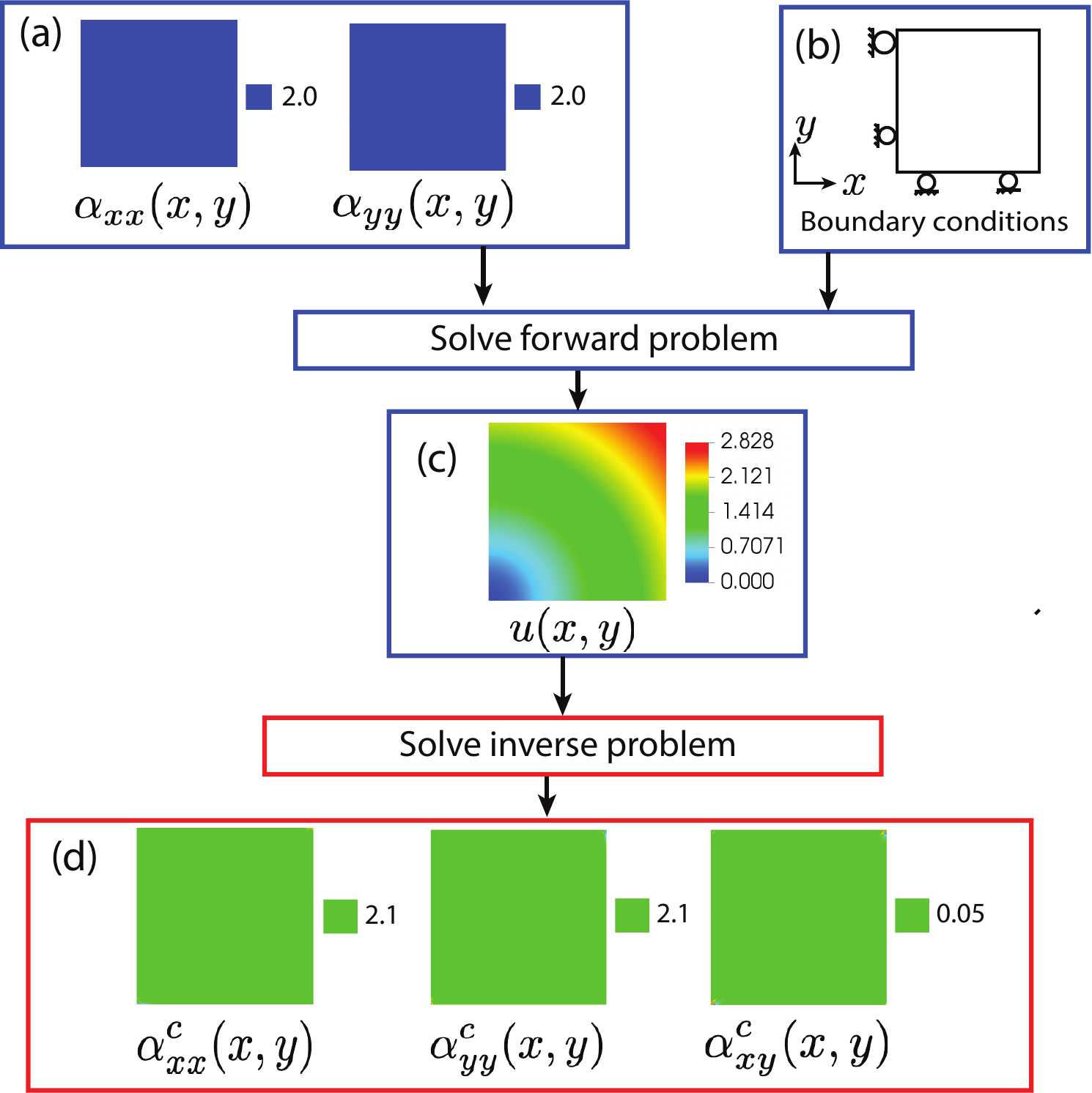}
\caption{Verification of the inverse framework for an isotropic material with uniform CTE under the assumption of heterogeneous $\boldsymbol{\alpha}^c({\bf X})$. (a) The assumed uniform CTE distribution. (b) Applied boundary conditions. (c) Displacement field from the forward problem for $\Delta T = 1^\circ C$. (d) Spatially varying CTE field $\boldsymbol{\alpha}^c({\bf X})$ recovered by the inverse framework, showing near-uniform values in the domain interior.}
\label{fig:heterogeneousCTE}
\end{figure}

The workflow and results are presented in Figure~\ref{fig:heterogeneousCTE}. Despite the additional degrees of freedom (total number of unknowns in the system of equations), the inverse framework recovers a nearly uniform CTE distribution, with displayed diagonal values of approximately 2.1, corresponding to a $5\%$ deviation from the prescribed value of 2.0.

\paragraph{Boundary discrepancies}
A closer examination of the results obtained under the heterogeneous assumption reveals localized errors near the boundary of the domain. While the CTE values in the interior are close to the true distribution, isolated boundary-adjacent elements exhibit significant deviations---both overshoots and undershoots from the expected values. These boundary discrepancies seem to arise from the imposed displacement constraints that locally constrain thermal expansion and induce local displacement gradients. The inverse formulation considered in this work does not employ any methods to resolve these local effects near the boundaries. Such issues may be mitigated by incorporating an additional boundary penalization within the inverse formulation, and will be addressed in future work. Due to these observed boundary discrepancies, when applying the framework to experimental data, CTE values obtained near the boundaries should be interpreted with caution, while the interior values are more accurate.

\subsubsection{Orthotropic materials}
\label{sec:orthotropic}

\paragraph{Motivation} Biological tissues often exhibit directional dependence in their thermal and mechanical properties due to underlying microstructural features such as aligned collagen fibers or vascular networks. To verify that the inverse framework can accurately characterize such anisotropic behavior, we consider orthotropic materials in which the CTE differs along the principal material directions. A key issue is the misalignment of the computational coordinate system with the material axes. For these orthotropic tests, the framework should recover the off-diagonal component $\alpha_{xy}$ introduced by the coordinate transformation.

\paragraph{Problem setup}
\textcolor{black}{Consider a square domain $\Omega\mathrel{=} [0, 1] \times [0, 1]$, discretized into $128\times128$ bilinear elements, and assume that the material follows the linear thermoelasticity model with a uniform Young's modulus $E = 10$ kPa and Poisson's ratio $\nu = 0.3$. The domain is subjected to a temperature increment of $\Delta T = 1^\circ C$ under displacement boundary conditions $u_x = 0|_{x=0}$ and $u_y = 0|_{y=0}$, which constrain rigid body motion while permitting free thermal expansion. }

We consider orthotropic materials with CTE defined in the material frame (denoted by subscripts 1 and 2) and misaligned with the computational $x$-$y$ frame by a rotation angle $\theta$. The CTE tensor transforms according to standard tensor rotation rules:
\begin{equation*}
\boldsymbol{\alpha}^{(x,y)} = \mathbf{Q}(\theta) \, \boldsymbol{\alpha}^{(1,2)} \, \mathbf{Q}^T(\theta)
\end{equation*}
where $\mathbf{Q}(\theta)$ is the rotation matrix. This transformation can generate a non-zero $\alpha_{xy}$ in the computational frame even when $\alpha_{12} = 0$ in the material frame. We examine two cases with different rotation angles to verify that the framework correctly handles this coupling.

\paragraph{Case 1: Material axes at $45^\circ$}

Consider an orthotropic material with CTE values $\alpha_{11} = 2.0$ and $\alpha_{22} = 1.0$ in the material frame, with principal axes rotated $45^\circ$ counter-clockwise from the $x$-$y$ axes. The coordinate transformation yields the following CTE components in the computational frame: $\alpha_{xx} = 1.5$, $\alpha_{yy} = 1.5$, and $\alpha_{xy} = 0.5$.

\begin{figure}[!htbp]
\centering
\includegraphics[scale=0.45]{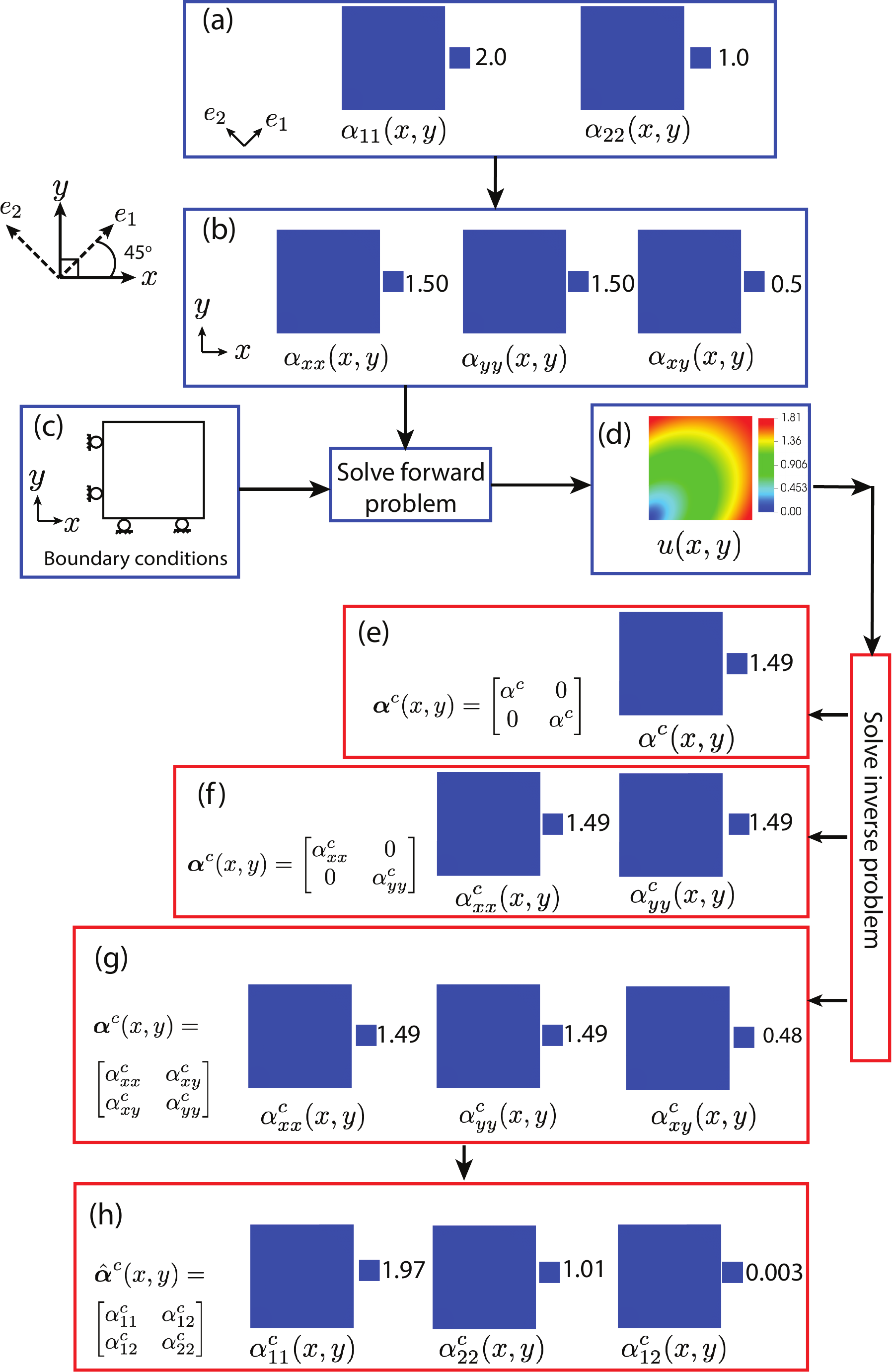}
\caption{Verification of the inverse framework for an orthotropic material with principal axes at $45^\circ$ to the computational frame. (a) CTE components in the material frame  $e_1$-$e_2$ . (b) CTE components in the $x$-$y$ frame after coordinate transformation. (c) Applied boundary conditions. (d) Displacement field for $\Delta T = 1^\circ C$. (e)–(g) CTE recovered in the $x$-$y$ frame under three tensor assumptions: (e) isotropic, (f) diagonal, (g) full symmetric. (h) Recovered CTE transformed back to the material frame, confirming close agreement with the assumed values $\alpha_{11} = 2.0$, $\alpha_{22} = 1.0$.}
\label{fig:orthotropic45}
\end{figure}

The workflow and results obtained are presented in Figure~\ref{fig:orthotropic45}. We solve the forward problem using the transformed CTE values and apply the inverse framework under the assumption that the CTE tensor has three independent components. The results demonstrate excellent agreement: the framework recovers CTE values in the $x$-$y$ frame that closely match the transformed input values. Furthermore, when the computed $\boldsymbol{\alpha}^c$ is transformed back to the material frame, the recovered values $\alpha^c_{11}$ and $\alpha^c_{22}$ agree well \textcolor{black}{(relative error within $1.5\%$)}with the originally assumed material properties.

\paragraph{Case 2: Material axes at $30^\circ$}

To further verify the framework under a different orientation that produces unequal diagonal components in the computational frame, we consider an orthotropic material with $\alpha_{11} = 3.0$, $\alpha_{22} = 1.0$, and $\alpha_{12} = 0$, with principal axes rotated $30^\circ$ counter-clockwise. The coordinate transformation yields: $\alpha_{xx} = 2.5$, $\alpha_{yy} = 1.5$, and $\alpha_{xy} = 0.86$.

\begin{figure}[!htbp]
\centering
\includegraphics[scale=0.45]{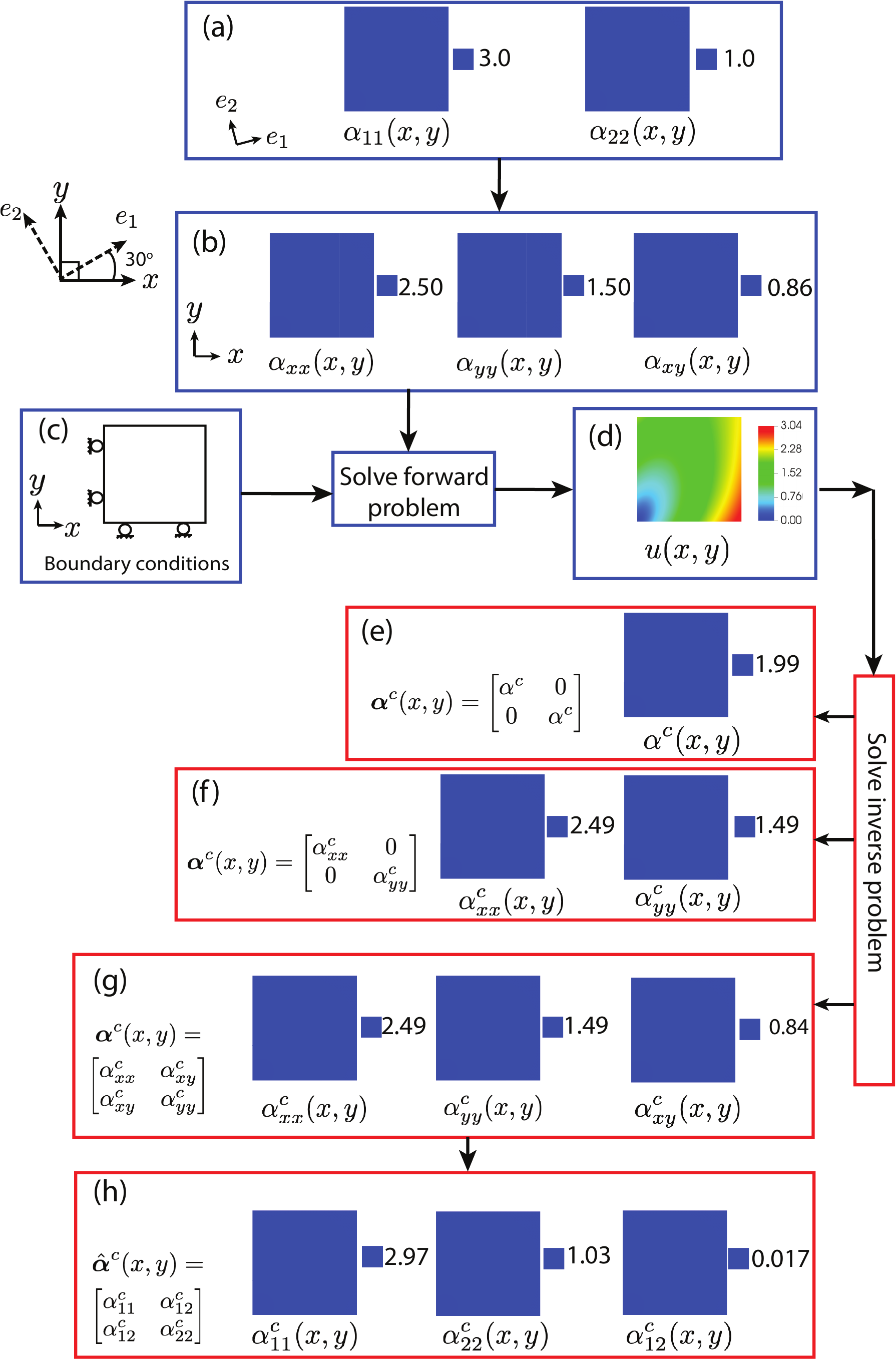}
\caption{Verification of the inverse framework for an orthotropic material with principal axes at $30^\circ$ to the computational frame. (a) Material orientation schematic. (b) CTE components in the $x$-$y$ frame: $\alpha_{xx} = 2.5$, $\alpha_{yy} = 1.5$, $\alpha_{xy} = 0.86$. (c) Applied boundary conditions. (d) Displacement field for $\Delta T = 1^\circ C$. (e)–(g) CTE recovered under three tensor assumptions. (h) Recovered CTE in the material frame, confirming $\alpha^c_{11} \approx 3.0$, $\alpha^c_{22} \approx 1.0$.}
\label{fig:orthotropic30}
\end{figure}

The verification workflow and results are presented in Figure~\ref{fig:orthotropic30}. As in the previous case, the inverse framework accurately recovers the CTE components in the computational frame, and the back-transformed values in the material frame agree \textcolor{black}{(relative error within 1\%)} with the assumed properties.\\

\noindent  The two orthotropic examples demonstrate important capabilities of the inverse framework:
\begin{itemize}
    \item \textit{Anisotropic dependence:} The framework correctly recovers the direction-dependent thermal expansion coefficients, as evidenced by the recovery of distinct $\alpha^c_{xx}$ and $\alpha^c_{yy}$ values and non-zero $\alpha^c_{xy}$. The recovered CTE, when transformed to the material frame, agrees with the originally assumed values for the two orientations tested.
    \item \textit{Effect of the assumed tensor structure:} The full symmetric representation recovers all components of the rotated CTE tensor. The isotropic and diagonal representations cannot capture its non-zero off-diagonal component.
\end{itemize}
These results demonstrate recovery of the full CTE tensor for the two rotated, spatially uniform examples. Further, this shows that the inverse framework is well-suited for characterizing anisotropic thermal expansion in materials where the principal directions may not be known \textit{a priori}—a common situation in biological tissue applications.

\subsection{Two-dimensional verification: Spatially varying CTE distributions}
\label{sec:2D_heterogeneous}

In the previous sections, we verified the accuracy of the presented inverse framework for materials with spatially uniform CTE distributions. However, biological tissues--- the primary application target of this work---exhibit inherent heterogeneity arising from variations in composition, microstructure, and vasculature. Characterizing such spatially varying thermal properties is essential for accurate treatment planning in thermal therapies. In this section, we assess the inverse framework for problems with spatially varying CTE functions, representing a significantly more challenging test case.

\subsubsection{Problem setup}
\label{sec:hetero_setup}

We consider a rectangular domain $\Omega\mathrel{=}[0,1]\times[0,1]$ and assume that the material follows the linear thermoelasticity model with uniform Young's modulus $E = 10$ kPa and Poisson's ratio $\nu = 0.3$. The domain is subjected to the roller boundary conditions shown in Figures~\ref{fig:2Dexample1_New} and~\ref{fig:2Dexample2_New} and a temperature change of $\Delta T = 1^\circ C$. The mesh consists of $128\times128$ bilinear quadrilateral elements, with $(x_1^e, x_2^e)$ denoting the centroid coordinates of element $\Omega_e$.

We examine two prescribed CTE distributions of increasing complexity:
\begin{itemize}
    \item \textit{Separable distribution:} The variations in $\alpha_{xx}$ and $\alpha_{yy}$ depend on different spatial coordinates, i.e., $x^e_1$ and $x^e_2$ respectively, producing stripe-like patterns.
    \item \textit{Non-separable distribution:} The variations in $\alpha_{xx}$ and $\alpha_{yy}$ depend on both coordinates simultaneously, i.e., $x^e_1$ and $x^e_2$, producing a checkerboard-like pattern with variation in both coordinate directions.
\end{itemize}

In both cases, we assume $\alpha_{xy}({\bf X})=0$ for the forward problem, and correspondingly set $\alpha^c_{xy}({\bf X})=0$ in the inverse formulation. This allows us to focus on the framework's ability to recover the diagonal components $\alpha^c_{xx}({\bf X})$ and $\alpha^c_{yy}({\bf X})$ under spatially heterogeneous conditions.

\subsubsection{Case 1: Separable sinusoidal distribution}
\label{sec:example1}

We first consider a separable CTE distribution in which each diagonal component varies sinusoidally along a single coordinate direction:
\begin{align*}
\alpha_{xx}^e &= 2 + \sin(8\pi x_1^e) \\
\alpha_{yy}^e &= 2 + \cos(8\pi x_2^e) \\
\alpha_{xy}^e &= 0
\end{align*}

The sinusoidal variation of the CTE produces horizontal and vertical stripe-like patterns, causing $\alpha_{xx}({\bf X})$ and $\alpha_{yy}({\bf X})$ to oscillate in the range $[1.0, 3.0]$. The prescribed wavelength of 0.25 domain units tests the framework's ability to resolve spatial variations in the CTE field.

\begin{figure}[!htbp]
\centering
\includegraphics[scale=0.4]{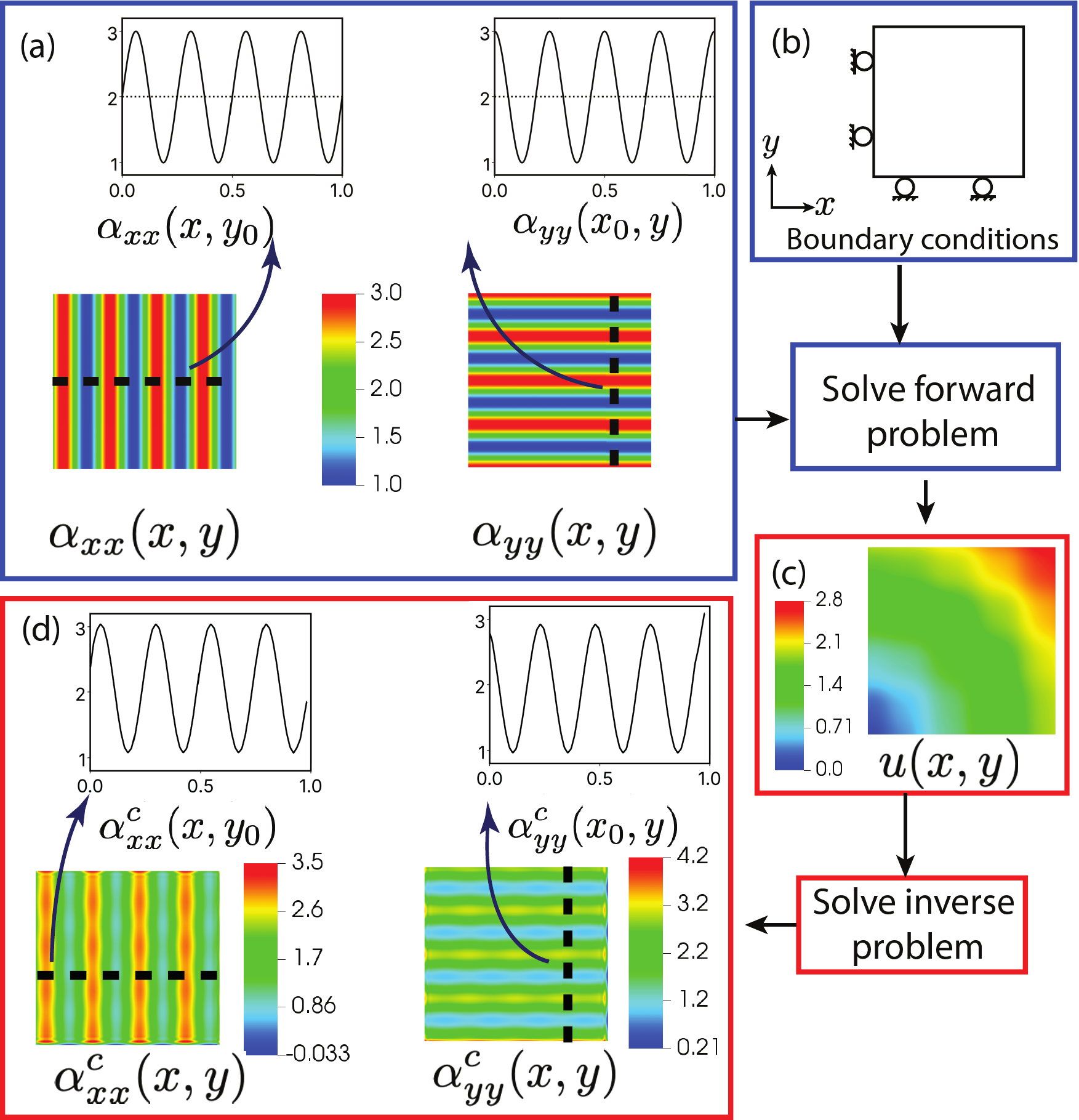}
\caption{Verification of the inverse framework for a separable sinusoidal CTE distribution. (a) The assumed CTE components $\alpha_{xx}({\bf X})$ and $\alpha_{yy}({\bf X})$, both varying in the range $[1.0, 3.0]$. (b) Boundary conditions. (c) The displacement field computed for $\Delta T = 1^\circ C$. (d) \textcolor{black}{The CTE components ${\alpha}^c_{xx}({\bf X})$ and ${\alpha}^c_{yy}({\bf X})$ recovered by the inverse framework. The line traces along the dotted line in each case show the exact variation of the respective CTE components.}}
\label{fig:2Dexample1_New} 
\end{figure}

The forward problem is solved to obtain the displacement field ${\bf u}({\bf X})$, which is then used to compute the strain field. The inverse framework is applied to recover the CTE distribution $\boldsymbol{\alpha}^c({\bf X})$. The complete workflow and results are presented in Figure~\ref{fig:2Dexample1_New}.

The results show that the inverse framework captures the qualitative spatial pattern of the CTE distribution. The recovered fields $\alpha^c_{xx}({\bf X})$ and $\alpha^c_{yy}({\bf X})$ exhibit the prescribed stripe-like patterns. However, we observe significant quantitative deviations: while the assumed values lie in $[1.0, 3.0]$, the computed values span $\alpha^c_{xx}({\bf X}) \in (-0.033, 3.5)$ and $\alpha^c_{yy}({\bf X}) \in (0.21, 4.2)$. These deviations manifest as:
\begin{itemize}
    \item \textit{Amplitude overshoot:} Maximum recovered values exceed the true maximum of 3.0.
    \item \textit{Amplitude undershoot:} Minimum recovered values fall below the true minimum of 1.0, including small negative values near the boundaries.
\end{itemize}

The recovered fields retain the stripe orientation and spatial pattern of the prescribed distributions, but their magnitudes differ.

\subsubsection{Case 2: Non-separable sinusoidal distribution}
\label{sec:example2}

We next consider a non-separable distribution in which both diagonal components depend on both spatial coordinates:
\begin{align*}
\alpha_{xx}^e &= 2 + \sin(6\pi x_1^e)\sin(6\pi x_2^e) \\ 
\alpha_{yy}^e &= 2 + \cos(6\pi x_1^e)\cos(6\pi x_2^e) \\
\alpha_{xy}^e &= 0
\end{align*} 

The assumed distribution produces a checkerboard-like pattern with localized maxima and minima distributed throughout the domain. Although the spatial frequency along each coordinate is lower than in Case 1 (wavelength of 0.33 units), the non-separable structure creates a more complex strain field with variation in both coordinate directions. Despite the different spatial frequencies from Case 1, the assumed CTE distribution keeps $\alpha_{xx}({\bf X})$ and $\alpha_{yy}({\bf X})$ in the range $[1.0, 3.0]$.

\begin{figure}[!htbp]
\centering
\includegraphics[scale=0.4]{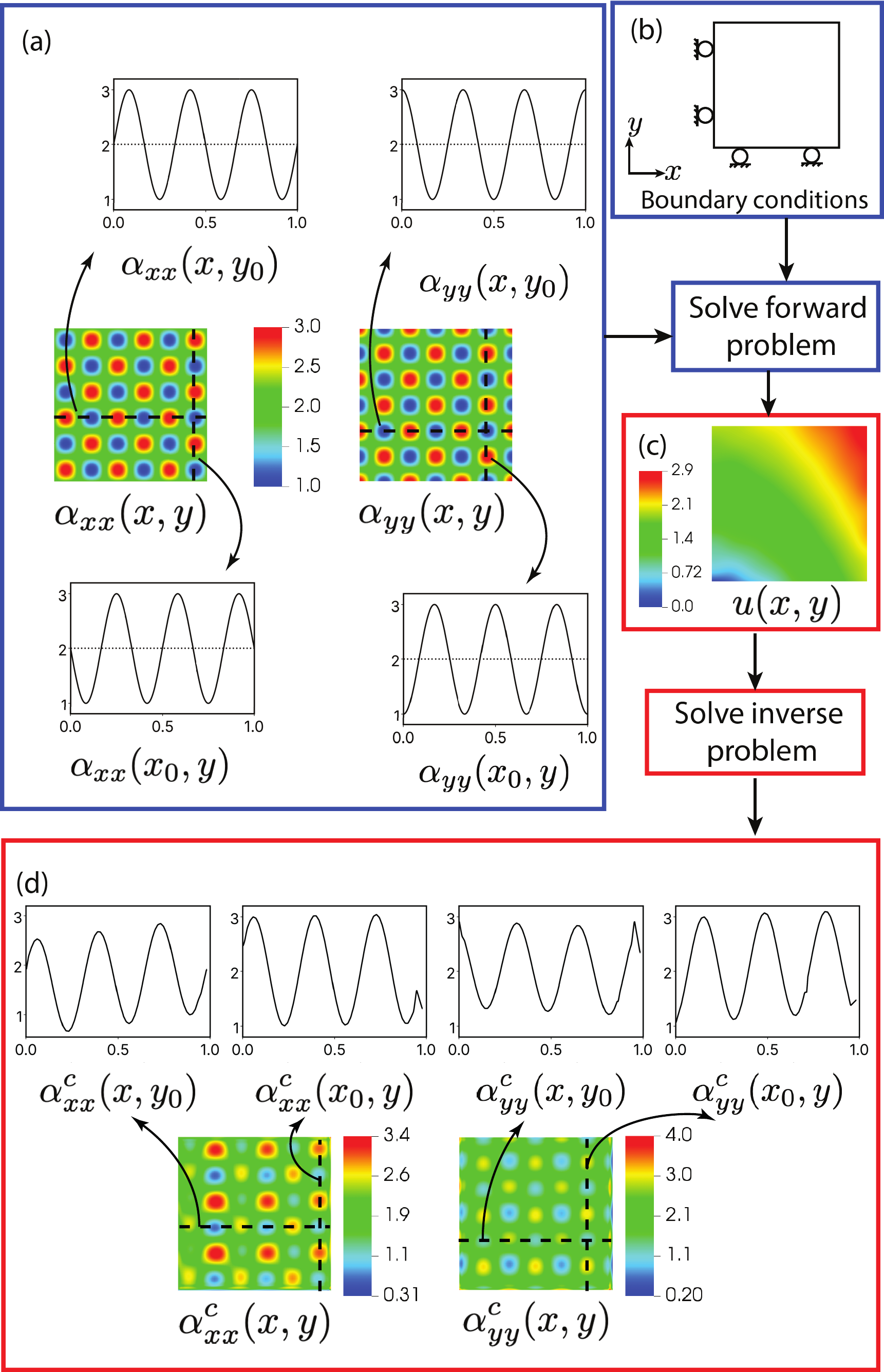}
\caption{Verification of the inverse framework for a non-separable sinusoidal CTE distribution. (a) The assumed CTE components $\alpha_{xx}({\bf X})$ and $\alpha_{yy}({\bf X})$ exhibiting a checkerboard-like pattern. (b) Boundary conditions. (c) The computed displacement field. (d) \textcolor{black}{The recovered CTE components $\alpha^c_{xx}({\bf X})$ and $\alpha^c_{yy}({\bf X})$. The line traces along the dotted line in each case show the exact variation of the respective CTE components.}}
\label{fig:2Dexample2_New}
\end{figure}

For the verification of the inverse framework, we follow the same procedure as Case 1. The workflow and results are presented in Figure~\ref{fig:2Dexample2_New}.

As in Case 1, the inverse framework captures the qualitative spatial structure of the prescribed CTE distribution. The recovered checkerboard pattern in both $\alpha^c_{xx}({\bf X})$ and $\alpha^c_{yy}({\bf X})$ resembles the assumed distribution, with maxima and minima located at the corresponding spatial positions. However, as expected, some quantitative discrepancies remain between the prescribed and recovered CTE values, including amplitude overshoots and undershoots.

\subsubsection{Observations}
\label{sec:hetero_comparison}
Both heterogeneous examples exhibit recovery errors, and the errors increase with an increase in the degree of spatial heterogeneity in the CTE. The non-separable distribution in Case 2 introduces coupled spatial variation in the prescribed thermal strain - this generates a more complex strain field with significant shear components and localized spatial gradients. This coupled spatial variation may contribute to the observed reconstruction errors, although its effect on the sensitivity of the inverse problem requires further assessment. For both cases, the largest errors in the computation of the CTE distribution are reported near the domain boundaries. At the boundaries, the displacement constraints and the spatially varying thermal expansion interact more strongly leading to higher solution discrepancies at the boundaries than the domain interiors. 

While it is known that negative CTE values are possible in architectured materials and metamaterials, the assumed distributions in these examples are strictly positive. The computed negative values therefore represent reconstruction errors, rather than physical thermal contraction. In practical applications, such anomalous values—particularly those occurring near boundaries—should be assessed for sensitivity to discretization and boundary treatment before being given a physical interpretation.\\

In these examples, the framework strongly recovers the spatial structure of heterogeneous CTE distributions, including the pattern type (stripes vs.\ checkerboard), orientation, and characteristic length scale of the variations. While the recovered CTE values exhibit systematic deviations from the true values, including amplitude overshoots, undershoots, and occasional sign changes, these errors are bounded and provide good qualitative and quantitative estimation of the underlying CTE heterogeneity - this is a significant improvement over current approaches that seek to get a reduced order estimate of spatially varying CTE in biological tissues.

\clearpage
\section{Application: Coefficient of thermal expansion of porcine liver}
In this section, we estimate the CTE of porcine liver specimens using the inverse modeling framework. We employ 2D Digital Image Correlation (DIC) \citep{mcghee2023high} to monitor surface displacement and determine the corresponding strain in tissue samples subjected to controlled temperature changes in a water bath.

\subsection{Experimental setup} \label{sec:exp}
\subsubsection{Porcine liver sample preparation}\label{sec:prep}
Porcine liver was obtained from a local butcher within 1 hour of slaughter and kept in an ice bath for transportation. Cylindrical samples of the liver tissue were created using a 10 mm biopsy punch. Subsequently, a 14\% gelatin solution was prepared and brought to 37$^{\circ}$ C. The cylindrical tissue samples were then placed in a rectangular mold and gelatin was poured in. To set the gelatin around the cylinder, the sample was placed in an ice bath. Once set, the gelatin was removed from the mold and placed on the bench. A safety razor was used to create 1 mm slices of the cylindrical specimen. The top surface of the tissue sample was slightly dried using a clean room towel. Inkjet toner powder was subsequently sprayed toward the surface of the tissue, creating a speckle pattern. Finally, the sample was placed in a water bath chamber for further analysis.

\begin{figure}[!htbp]
\centering
\includegraphics[width = 0.8\textwidth]{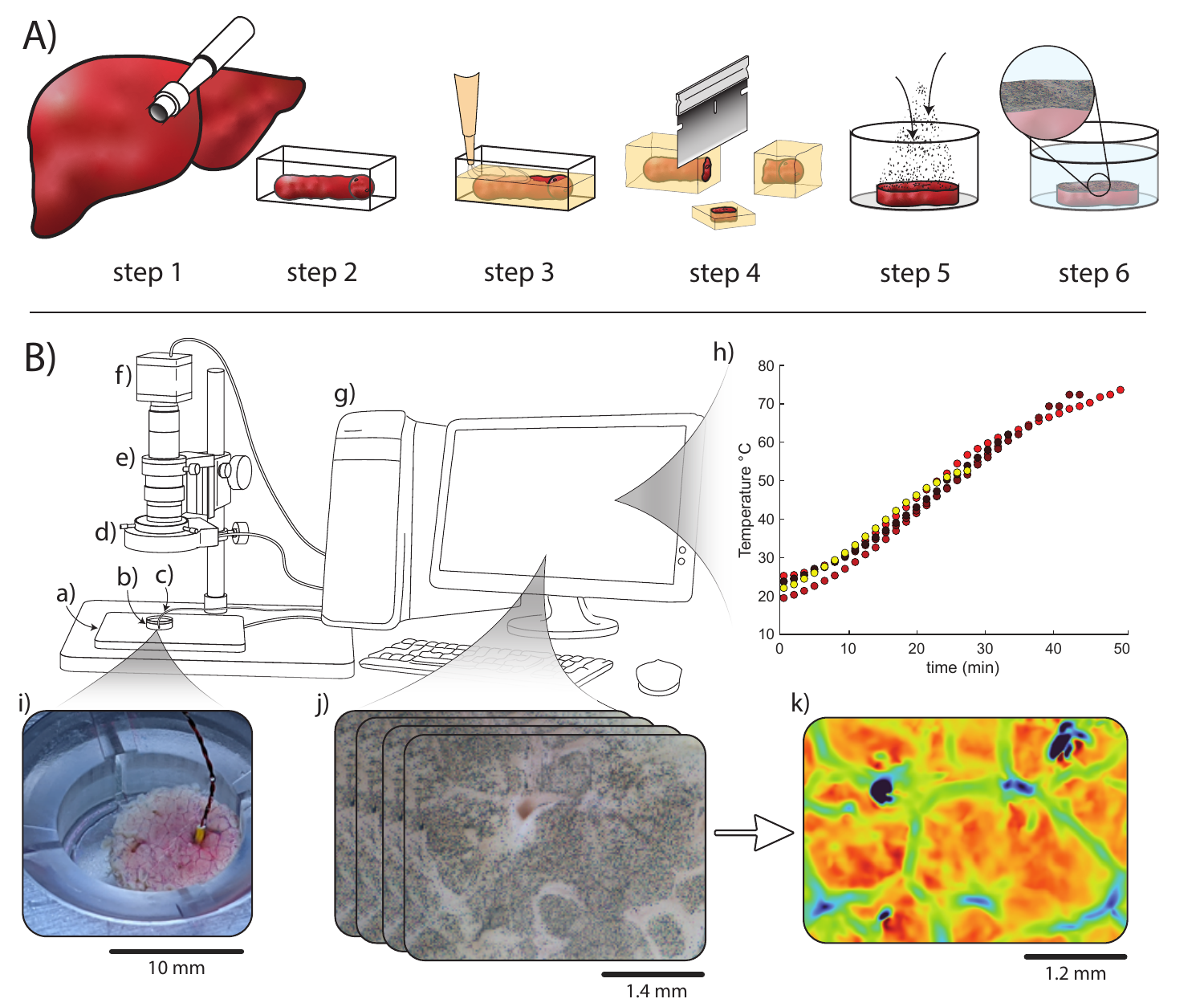}
\caption{A graphical overview of the fabrication method for creating thin porcine liver slices with a speckle pattern sprayed on the surface. A) Biopsies of porcine liver are collected and placed into rectangular molds. Gelatin heated to 37.5 $^{\circ}$ C is then pipetted into the mold and the sample is placed on ice to set the gelatin. Demolded gelatin is then sliced into multiple 1~mm thick samples. Inkjet toner is sprayed onto the surface of the samples and finally deionized water fills the vessel containing the sample. B) Prepared samples b) are placed on a heater a) and a thermocouple c) is placed on the sample. This setup is placed below a microscope with an attached CCD camera e) and ring light f). Both the CCD camera and heatbed are controlled by a computer g). The heatplate is set to heat the sample at a rate of $\sim$ 3-4 $^{\circ}$ C per minute h). The sample i) is then imaged at thirty frames per minute to capture a series of images j) which are processed via DIC to produce full-field strain maps k).}
\label{fig:GraphicalOverview}
\end{figure}

\subsubsection{Experimental apparatus and data collection}\label{sec:test}
A hotplate (Figure ~\ref{fig:GraphicalOverview}(a)) composed of an aluminum plate and a silicone heat pad is regulated by a TC-720 PID controller and set to a heat ramp from room temperature to 70 $^{\circ}$ C at a rate of $\sim$ 3 $^{\circ}$ C per minute. The sample and water bath chamber (Figures ~\ref{fig:GraphicalOverview}(b, c)) are then placed on the hot plate. A thermal probe that controls the hot plate is inserted into the tissue far from the imaging area (Figure~\ref{fig:GraphicalOverview}(i)). A microscope setup with a CCD camera is connected to a computer to continuously record the experiment at thirty frames per minute with a field of view of 4.5~mm $\times$ 3.3~mm and a resolution of $1288 \times 964$ pixels, giving an image scale of approximately 3.5 $\mu$m/pixel (Figures~\ref{fig:GraphicalOverview}(d, e, f, g)). The sample is then positioned to optically align a region of interest on the tissue with the camera. The experiment is then initiated by recording the video while the temperature controller begins to increase the temperature. The temperature over time is recorded for every frame as shown in Figure~\ref{fig:GraphicalOverview}(h) for each sample. The images were post-processed using StackReg \citep{Thevenaz1998-ax} (an ImageJ plugin) to register each image to a reference, removing any rigid-body motion of the tissue relative to the camera. These images were then cropped to remove any unwanted margins created during the registration process.

\subsubsection{Analysis of full-field data}
\label{sec:dic}
During the temperature ramp, three images of the tissue response were taken for every degree increase in temperature. These images were processed using corALate\citep{McGhee2023-bl}, a custom-developed digital image correlation software package featuring augmented Lagrangian digital image correlation (ALDIC) \citep{Yang2022-kk} that accepts a 2D image stack shown in Figure~\ref{fig:GraphicalOverview}(j) and outputs the full-field displacement and strain information. An example of the minimum principal strain is shown in Figure~\ref{fig:GraphicalOverview}(k). The software was configured following best practices \citep{Sutton2009-oy}, with a window of 40 pixels and a subset spacing of 16 pixels. The smallest speckles were at least 4 pixels in diameter, with at least 3 speckles in each window. Image acquisition, as well as the analysis presented in further sections, was performed for multiple samples. However, here we present the strain data and results obtained through inverse modeling for a single sample. Sample images were taken at different temperatures between approximately 35$^\circ C$ and 50$^\circ C$, specifically at 35.66, 36.43, 37.24, 37.75$^\circ C$ etc. However, we present our analysis at four different nominal temperatures, i.e., 36, 40, 46 and 50 $^\circ C$. Because images were recorded during continuous heating, the selected images do not correspond exactly to these nominal temperatures.
\par
\begin{figure}[!htbp]
\centering
\includegraphics[scale=0.4]{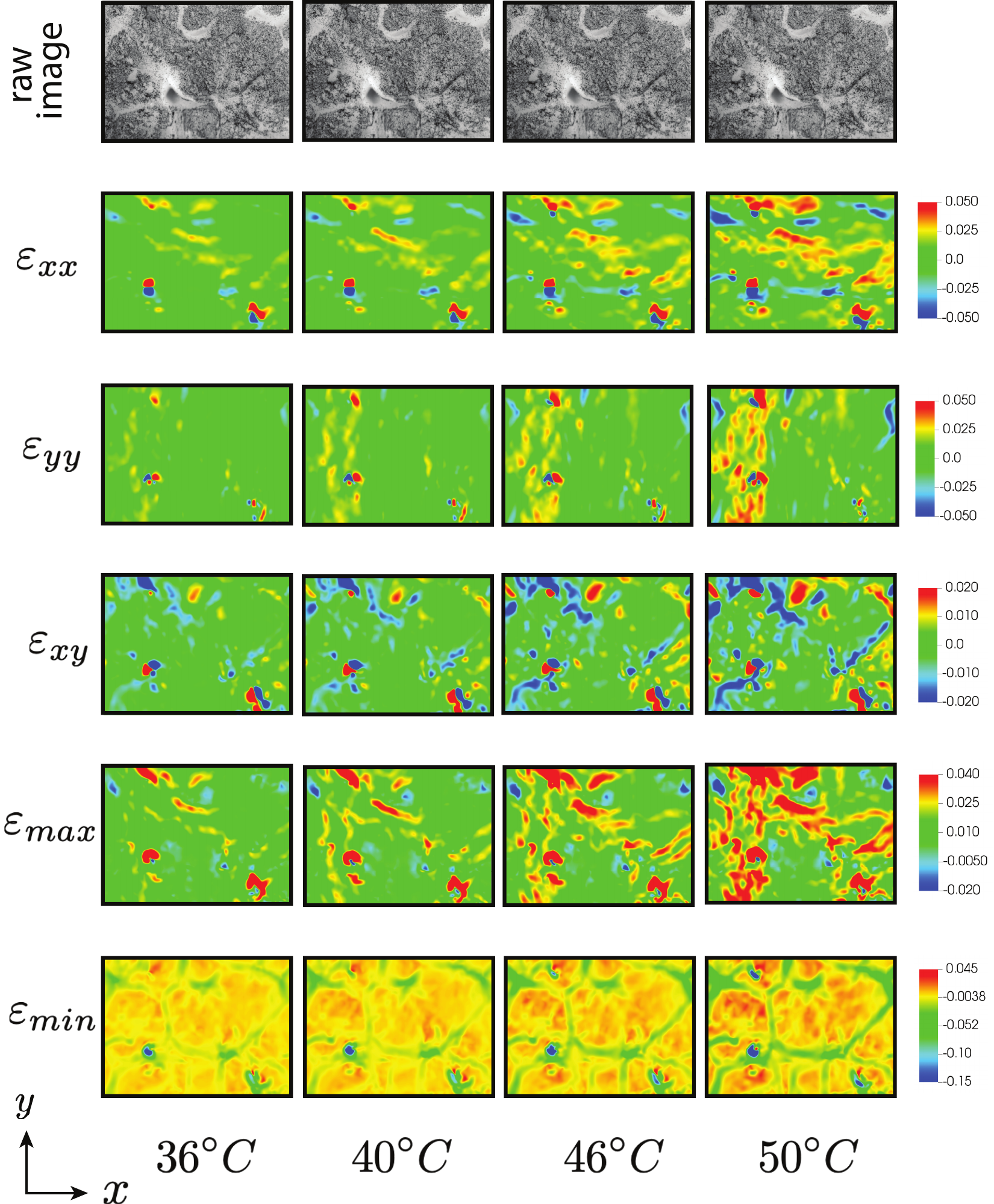}
\caption{Raw image taken and the normal strain ($\varepsilon_{xx}, \varepsilon_{yy}$) and shear strain ($\varepsilon_{xy}$) components obtained through DIC, and the principal strains ($\varepsilon_{max}, \varepsilon_{min}$) computed at nominal temperatures of 36, 40, 46, 50$^\circ C$.}
\label{fig:strainPlotsReference}
\end{figure}

Using the recorded images, we obtain the displacement field and strain field, relative to a reference state at 23$^\circ C$. The displacement field is computed by tracking the speckle pattern relative to the reference image. The CTE is calculated using the strain fields obtained and the inverse model presented. In Figure~\ref{fig:strainPlotsReference} we present the raw image taken, and the normal and shear strain components along with the maximum and minimum principal strains at nominal temperatures of 36, 40, 46 and 50$^\circ C$.

\subsection{Inverse modeling} 
\label{sec:resultsApplication}
Having obtained the full-field strain data from DIC measurements, we now apply the inverse framework developed in Section~2.2 to compute the CTE of the porcine liver tissue. The application of the inverse model to experimental data requires careful consideration of the strain field representation and the temperature increments used for CTE calculation.

\subsubsection{Incremental strain formulation}
The inverse framework requires the strain field corresponding to a known temperature increment $\Delta T$. Since the DIC measurements track surface displacements relative to a reference state at $23^\circ C$, the strain field $\boldsymbol{\varepsilon}(T=T_k)$ at any temperature $T_k$ represents the cumulative strain from the reference temperature. To compute the CTE at a given nominal temperature, we employ incremental strains computed as the difference between strain fields at two closely spaced temperatures:
\begin{align*}
\Delta\boldsymbol\varepsilon_{36^\circ C} = {\boldsymbol\varepsilon}_{36.43^\circ C}- {\boldsymbol\varepsilon}_{35.66^\circ C} \qquad \qquad  \Delta\boldsymbol\varepsilon_{40^\circ C} = {\boldsymbol\varepsilon}_{40.02^\circ C}- {\boldsymbol\varepsilon}_{39.22^\circ C} \\
\Delta\boldsymbol\varepsilon_{46^\circ C} = {\boldsymbol\varepsilon}_{46.33^\circ C}- {\boldsymbol\varepsilon}_{45.74^\circ C} \qquad \qquad 
\Delta\boldsymbol\varepsilon_{50^\circ C} = {\boldsymbol\varepsilon}_{50.16^\circ C}- {\boldsymbol\varepsilon}_{49.62^\circ C} 
\end{align*}
The subscripts denote nominal temperature labels for the measurement intervals. The corresponding measured temperature increments are:
\begin{align*}
\Delta T_{36^\circ C} &= (36.43-35.66)\,{}^\circ C = 0.77^\circ C,
& \Delta T_{40^\circ C} &= (40.02-39.22)\,{}^\circ C = 0.80^\circ C, \\
\Delta T_{46^\circ C} &= (46.33-45.74)\,{}^\circ C = 0.59^\circ C,
& \Delta T_{50^\circ C} &= (50.16-49.62)\,{}^\circ C = 0.54^\circ C.
\end{align*}
For each interval, the inverse system pairs the incremental measured strain in the problem residual $\mathbf{R}$ with the corresponding temperature increment in the problem Jacobian $\mathbf{K}$. This incremental use of the linear thermoelastic formulation assumes a common reference configuration, an elasticity tensor that is unchanged over the interval, and consistent incremental boundary conditions. Each recovered CTE represents an effective value over that interval.

\begin{figure}[!htbp]
\centering
\includegraphics[scale=0.5]{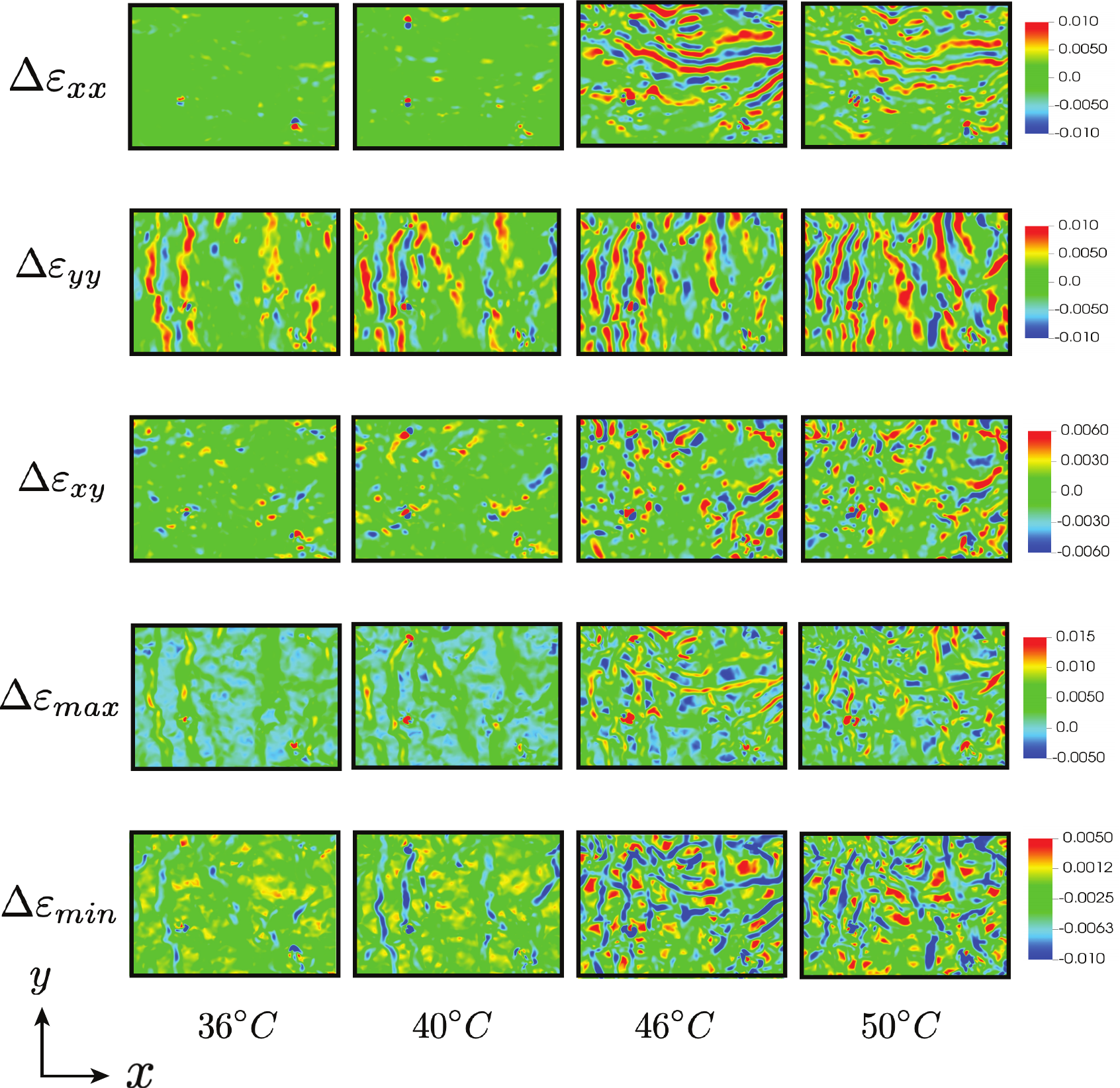}
\caption{Incremental strains of the normal components ($\Delta\varepsilon_{xx}$, $\Delta\varepsilon_{yy}$), shear component ($\Delta\varepsilon_{xy}$), and the principal strains ($\Delta\varepsilon_{max}$, $\Delta\varepsilon_{min}$) computed at nominal temperatures of $36^\circ C$, $40^\circ C$, $46^\circ C$, and $50^\circ C$.}
\label{fig:strainPlotsIncremental}
\end{figure}

The choice of incremental strains over cumulative strains is to capture any potential temperature dependence of CTE, as using cumulative strains would average the response over the larger temperature interval between $23^\circ C$ and the measurement temperature. The incremental strain components and corresponding incremental principal strains at each nominal temperature are presented in Figure~\ref{fig:strainPlotsIncremental}.

\subsubsection{Numerical implementation}
To apply the inverse framework within the finite element formulation, the strain data obtained from DIC must be mapped onto a computational mesh. We use a finite element mesh of $540 \times 376$ elements. The DIC strain data are mapped to this mesh, with the strain taken as constant within each element. Alternative mesh configurations are possible, but would require appropriate projection (e.g. $L^2$ projection) of the strain field onto the finite element basis. We compute the CTE of the porcine liver tissue under the assumption of a near homogeneous CTE, where a single CTE tensor is recovered for the entire tissue sample.

\subsubsection{Results}
Following the verification strategy established in Section~\ref{sec:isotropic}, we first apply the inverse framework assuming a spatially uniform CTE throughout the tissue. As in the verification examples, we consider three tensor structures of increasing complexity: (i) isotropic, (ii) diagonal anisotropic, and (iii) full symmetric tensor. The computed CTE values at each nominal temperature are presented in Table~\ref{table:homogeneousCTEliverTissue}.

\begin{table}[!htbp]
\centering
\caption{CTE ($\boldsymbol\alpha^c$) of porcine liver tissue computed at different nominal temperatures using the incremental strain field ($\Delta\boldsymbol\varepsilon$), assuming a homogeneous CTE throughout the tissue. Results are presented for the three tensor forms of CTE considered here: isotropic, diagonal anisotropic, and the full symmetric tensor. All CTE components are reported in $^\circ C^{-1}$.}
\label{table:homogeneousCTEliverTissue}
\begin{tabular}{|c|c|p{9em}|p{9em}|}
\hline
 \shortstack{Nominal\\temperature} &  $\{\boldsymbol\alpha^c \}=\begin{bmatrix}\alpha^c & 0 \\ 0 & \alpha^c \end{bmatrix}$ &  $\{\boldsymbol\alpha^c \}=\begin{bmatrix}\alpha^c_{xx} & 0 \\ 0 & \alpha^c_{yy} \end{bmatrix}$ &  $\{\boldsymbol\alpha^c \}=\begin{bmatrix}\alpha^c_{xx} & \alpha^c_{xy} \\ \alpha^c_{xy} & \alpha^c_{yy} \end{bmatrix}$ \\
 \hline
\multirow{3}{5em}{{$36^\circ C$}} &  \multirow{3}{6em}{$\alpha{^c} = 7.3{\times}10^{-4}$} &  \multirow{3}{5em}{} &  {$\alpha^c_{xx}=4.95{\times}10^{-4}$} \\
& & $\alpha^c_{xx}=4.95{\times}10^{-4}$ & {$\alpha^c_{yy}=9.32{\times}10^{-4}$} \\
& &  $\alpha^c_{yy}=9.32{\times}10^{-4}$ &  {$\alpha^c_{xy}=6.49{\times}10^{-4}$}\\
\hline
 \multirow{3}{5em}{{$40^\circ C$}} & \multirow{3}{6em}{$\alpha{^c}=8.1{\times}10^{-4}$} &  \multirow{3}{5em}{} &  $\alpha^c_{xx}=1.5{\times}10^{-4}$ \\
& &  $\alpha^c_{xx}=1.5{\times}10^{-4}$ &  {$\alpha^c_{yy}=1.39{\times}10^{-3}$} \\
& &  $\alpha^c_{yy}=1.4{\times}10^{-3}$ &  {$\alpha^c_{xy}=1.38{\times}10^{-4}$}\\
\hline
\multirow{3}{5em}{{$46^\circ C$}} & \multirow{3}{6em}{$\alpha{^c}=3.27{\times}10^{-4}$} & \multirow{3}{5em}{} & $\alpha^c_{xx}=4.62{\times}10^{-5}$ \\
& & $\alpha^c_{xx}=4.62{\times}10^{-5}$ & $\alpha^c_{yy}=5.68{\times}10^{-4}$ \\
& & $\alpha^c_{yy}=5.68{\times}10^{-4}$ & $\alpha^c_{xy}=-3.89{\times}10^{-4}$\\
\hline 
\multirow{3}{5em}{{$50^\circ C$}} & \multirow{3}{6em}{$\alpha{^c}=6.5{\times}10^{-4}$} & \multirow{3}{5em}{} & $\alpha^c_{xx}=2.2{\times}10^{-4}$ \\
& & $\alpha^c_{xx}=2.2{\times}10^{-4}$ & $\alpha^c_{yy}=1.02{\times}10^{-3}$ \\ 
& &  $\alpha^c_{yy}=1.02{\times}10^{-3}$ & $\alpha^c_{xy}=2.2{\times}10^{-4}$\\
\hline
\end{tabular}

\end{table}

As can be seen from Table~\ref{table:homogeneousCTEliverTissue}, the computed CTE values are on the order of $10^{-4}$~$^\circ C^{-1}$, which is consistent with previously reported values for biological soft tissues in the literature~\citep{Dagro2021-cu,Wilkie1953-qu,Rabin2005-so,Fidanza1953-wl}. This agreement provides confidence that the inverse framework yields physically reasonable estimates of this biological tissue CTE.

When the diagonal anisotropic or full tensor assumptions are employed, the computed CTE exhibits distinct values along the $x$ and $y$ directions ($\alpha^c_{xx} \neq \alpha^c_{yy}$), with $\alpha^c_{yy}$ consistently larger than $\alpha^c_{xx}$ across all nominal temperatures. This directional dependence suggests that the analyzed specimen exhibits anisotropic thermal expansion, which can be attributed to the underlying microstructural organization of the tissue, such as the orientation of hepatic lobules or vascular structures. 

The CTE values may vary with temperature, but no monotonic trend is observed here across the temperature range examined. This non-monotonic behavior may reflect temperature-dependent changes in the tissue microstructure or hydration state during heating. Measurement noise and sensitivity of the inverse solution may also contribute to the observed variation. A more detailed investigation of the temperature dependence would require additional experiments with finer temperature resolution, replicate specimens, and uncertainty estimates.

The application of the inverse framework to experimental DIC measurements of porcine liver tissue yields CTE estimates that are in a range consistent with values reported in literature, and suggests an anisotropic thermal expansion response in the analyzed specimen. These results demonstrate the applicability of this inverse modeling framework for characterizing the CTE of biological tissues.

\section{Conclusion}

In this work, we develop and evaluate an inverse modeling framework for determining the coefficient of thermal expansion in heterogeneous biological tissues. The formulation presents the governing equations of linear thermoelasticity, constitutive relations, and boundary conditions relevant for CTE estimation in the framework of the Finite Element Method. Considering the most general case, the CTE is treated as a second-order symmetric tensor field that can vary spatially - thus enabling the characterization of both anisotropic and heterogeneous thermal expansion behavior.

The inverse problem is discretized in the weak form, and the resulting discrete equilibrium residual is minimized using a least-squares approach within the FE framework. The framework is verified through a comprehensive set of numerical examples with varying CTE distributions. The one-dimensional verification demonstrated that the framework accurately recovers spatially varying CTE distributions for the elastic-modulus mismatch considered. The two-dimensional verification with uniform CTE distributions confirmed the framework's ability to characterize both isotropic and orthotropic materials, with the orthotropic examples demonstrating correct recovery of anisotropic thermal expansion when the material principal axes are misaligned with the computational coordinate system. The verification examples with spatially heterogeneous CTE distributions showed that the framework successfully captures the qualitative spatial structure of CTE variations, including pattern type, orientation, and characteristic length scales, though some quantitative deviations remain in the recovered CTE values. The largest reconstruction errors in the heterogeneous verification examples are observed near the domain boundaries. The roles of boundary treatment, discretization, and sensitivity to errors in the strain data require further studies.

We then demonstrate the practical utility of the framework by applying it to experimental measurements of a porcine liver specimen under a spatially uniform CTE assumption. Full-field strain data are obtained using digital image correlation (DIC) for temperature intervals spanning approximately $35^\circ C$ to $50^\circ C$. The CTE values computed using the inverse framework are on the order of $10^{-4}$~$^\circ C^{-1}$, consistent with literature values for this soft tissue. The results suggest anisotropic thermal expansion behavior  in the analyzed specimen, with the CTE in one direction consistently larger than in the orthogonal direction - possibly due to the underlying microstructure of the tissue. No monotonic temperature dependence of the CTE is observed over the intervals examined.

Several directions for future work emerge from this study. First, the incorporation of regularization techniques, such as Tikhonov regularization or total variation penalties, could improve the robustness of the inverse solution and reduce the amplitude of overshoots and undershoots in the recovered CTE field. Second, extension of the numerical implementation to three dimensions would enable CTE tensor fields to be estimated throughout the specimen using digital volume correlation (DVC) data, which is particularly relevant for thick tissue samples. Third, a more comprehensive experimental study with multiple tissue samples and finer temperature resolution, together with uncertainty estimates, would provide a better understanding of the temperature dependence of CTE and inter-sample variability.


\section*{Declaration of Generative AI and AI-assisted technologies in the writing process}
The planning of research, its implementation, numerical framework development, code development and results generation were all done by the authors without use of any AI tools. However, an author (S.R) used a Generative AI tool (ChatGPT 6.0) to check and edit the text in this manuscript. 

\section*{Declaration of competing interest}
The authors declare that they have no known competing financial interests or personal relationships that could have appeared to influence the work reported in this paper.

\section*{Acknowledgements}
The authors (P.P and S.R) acknowledge the U.S. Office of Naval Research (ONR) funding under PANTHER award N00014-25-1-2008 through Dr. Timothy Bentley.

\bibliographystyle{cas-model2-names}
\bibliography{paperpile}

\end{document}